\documentclass[%
 reprint,
superscriptaddress,
footinbib,
bibnotes,
 amsmath,amssymb,
 aps,
pra,
floatfix,
]{revtex4-2}

\usepackage{graphicx}% Include figure files
\usepackage{dcolumn}% Align table columns on decimal point
\usepackage{bm}% bold math
\usepackage{physics}
\usepackage{dsfont}
\usepackage[dvipsnames]{xcolor}
\usepackage{enumitem}
\usepackage{placeins}
\usepackage[caption=false]{subfig}

\begin{document}

\title{Anomalous time-dependence of large-scale quasiparticle creation events in superconductors: Evidence for two-level system avalanches}% Force line breaks with \\

\author{M.~C.~Cassidy}
 \email{maja.cassidy@unsw.edu.au}
\affiliation{%
School of Physics, UNSW Sydney, Sydney, NSW 2052, Australia
}%
\author{Clare~C.~Yu}
 \email{cyu@uci.edu}
 \affiliation{Department of Physics and Astronomy, University of California, Irvine, Irvine, CA 92697, USA}
\author{S.~N.~Coppersmith}%
 \email{s.coppersmith@unsw.edu.au}
\affiliation{%
School of Physics, UNSW Sydney, Sydney, NSW 2052, Australia
}%

\date{\today}% It is always \today, today,

\begin{abstract}
Minimizing multi-qubit errors in superconducting quantum processors is important for achieving reliable quantum computation. Proposed causes of multi-qubit events include cosmic and gamma rays,  vibrations, and strain relaxations. However, recent measurements in a 5-qubit device [G. R. DiCarlo et al., arXiv:2602.18388] exhibit a reproducible complex time dependence that is inconsistent with these mechanisms. The experiments are consistent with the hypothesis that interacting two-level systems undergoing avalanche dynamics cause the correlated errors.  In this situation, strain can drive the two-level systems into a phase in which long-range avalanches are suppressed substantially, making the system more resistant to extrinsic quasiparticle generation mechanisms.
\end{abstract}

\maketitle

%\tableofcontents
\noindent
{\it Introduction:} 
Progress towards the manufacture of superconducting quantum processors has been remarkable~\cite{bravyi2022future,Jiang2025Advancements}, but experiments have revealed that these processors are occasionally subject to large decoherence events arising from quasiparticle bursts that are extended over large distances~\cite{vepsalainen2020impact,mcewen2022resolving,harrington2025synchronous,Liu_PhysRevLett.132.017001,Kono2024,Mannila2021p145,lin2026suppression,PhysRevLett.135.123601}.
These events cause multiple qubit errors that are especially challenging to correct.
These large-scale correlated events have been attributed to impacts from ionizing radiation such as cosmic rays and gamma rays~\cite{vepsalainen2020impact,mcewen2022resolving,harrington2025synchronous}, the effects of radiation leakage onto the qubits~\cite{Liu_PhysRevLett.132.017001}, and vibrations from a pulse-tube cryocooler~\cite{Kono2024,harrington2024quasiparticle,Liu_PhysRevLett.132.017001}.
Several experiments have measured quasiparticle excitation rates that decay with time after sample cooldown~\cite{Mannila2021p145,lin2026suppression,PhysRevLett.135.123601}.
This time dependence is
incompatible with excitation mechanisms such as cosmic rays, stray radiation, and vibrations from the pulsed-tube cooler, indicating that an intrinsic, on-chip mechanism for quasiparticle generation must also exist. It has been suggested that quasiparticle creation can also be caused by phonon ``earthquakes'' that release the large stresses that arise because the differential thermal contraction of different materials in the device~\cite{AnthonyPetersen2024,PhysRevLett.135.123601}.
For this stress release mechanism, the event rate should decrease monotonically in time as the stress is released.

Although each of the mechanisms listed above can produce large-scale events with excited quasiparticles, a recent experiment~\cite{dicarlo2026qubit} measures features that cannot be explained by any of them: it finds a rate of large correlated events that depends reproducibly and non-monotonically on the time after sample cooldown.
We argue here that the experiment observations 
are consistent with a mechanism 
where
strongly interacting two-level systems (TLS)~\cite{Yu1988p231}
near the metal-silicon interface of the device undergo a phase transition driven by large interfacial strain. 

A striking aspect of the data in Ref.~\cite{dicarlo2026qubit} is that for about 25 days after cooldown the 
frequency of long-range correlated events is consistent with that found in other experiments~\cite{mcewen2022resolving,PhysRevLett.133.240601,harrington2025synchronous}, a rate that experiments show is consistent with the rates of impacts of cosmic rays and gamma rays~\cite{Bratrud2025Measurement,Cardani2023Disentangling,DeDominicis2026Evaluating}.
However, about 25 days after sample cooldown the rate of long-range correlated events grows markedly, after which it decreases to a level that is a factor of 5-15 times smaller than it was for the first 25 days.
We will argue that the gamma and cosmic rays trigger avalanches of the TLS that in turn cause large correlated errors, and that
this drop in event rate 
arises because TLS avalanches are suppressed by the TLS ordering phase transition~\footnote{Ref.~\cite{thorbeck2023two} shows that TLS are important to the mechanism by which gamma rays cause decoherence of individual qubits~\cite{thorbeck2023two}}.
The substantial time delay between cooldown and onset of the transition is strikingly similar to an electric field-driven ordering transition in a relaxor ferroelectric~\cite{Colla2014}, which is also a system in which strain and electric dipoles are subject to a combination of frustrated dipolar forces and quenched disorder.
If strain-induced ordering of TLS does suppress correlated qubit events initiated by cosmic rays and gamma rays, then mitigation of the effects of cosmic and gamma rays could be achieved by strain engineering of the device chip, which is much more straightforward than shielding the quantum processor.

\begin{figure}[!htbp]
\centering
\includegraphics[width=0.98\columnwidth]{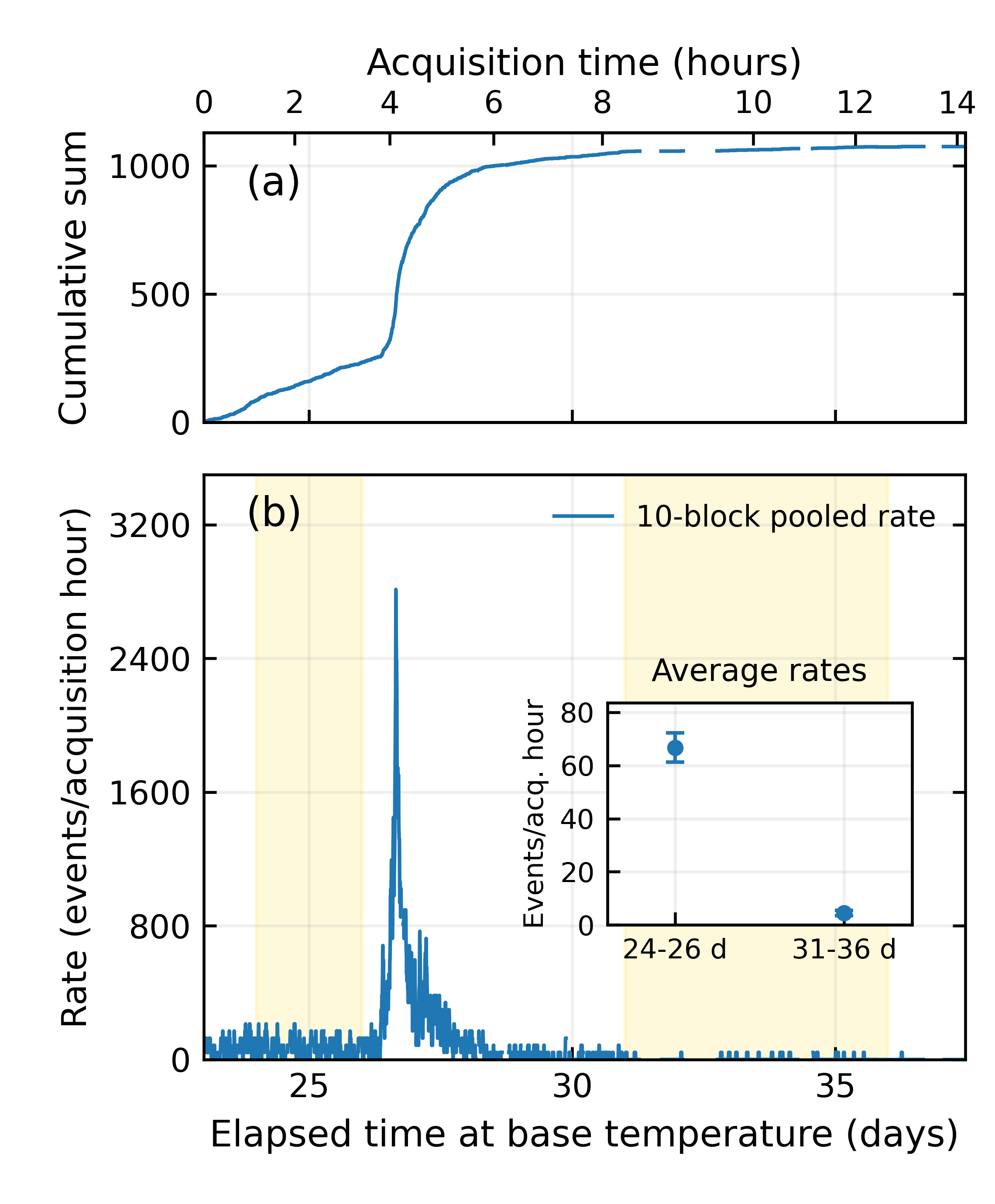}
\vskip -.4cm
\caption{Replotted data~\cite{dicarlo_2026_qubit_data} from Ref.~\cite{dicarlo2026qubit} showing ``surge'' and subsequent reduction in rate of correlated error events after sample cooldown.
(a): 
Cumulative number of detected events versus elapsed time at base temperature (bottom axis) and versus cumulative acquisition time (top axis). Acquisition time is the summed duration of the retained measurement blocks, including acquisition overhead but excluding waiting time between acquisitions.
The rate of increase in the cumulative number of events up through day 26 after cooldown is similar to those measured in other experiments~\cite{dicarlo2026qubit,mcewen2022resolving,PhysRevLett.133.240601}, but at about 26 days after cooldown the number of events surges for about a day, after which the cumulative number of events increases much more slowly than before day 26.
(b) Main panel: Event rate calculated in sliding windows of 10 acquisition blocks by dividing the total number of events in each window by its total acquisition time. Each block contains 400 circuit shots and contributes 8.448 seconds of acquisition exposure. This procedure is equivalent to a 10-point moving average of the rates of the individual blocks.
Windows do not span wall-clock gaps longer than 600 seconds.
The event rate near the ``surge'' changes by orders of magnitude, consistent with a possible phase transition.
Inset: Average of the event rate over the time intervals shaded in the main panel.
The rate of correlated events is much lower after the ``surge" ($4.51 \pm 1.03$ events/acquisition hour) than before it ($66.7 \pm 5.5$ events/acquisition hour).
\label{fig:dicarlo_fig_4_plus_rate}
}
\end{figure}
\noindent
{\it Key experimental results in Ref.~\cite{dicarlo2026qubit}}:  
Ref.~\cite{dicarlo2026qubit}
reports measurements from two devices, one with five working qubits and the other with seven working qubits.
The measurements of the seven-qubit device did not exhibit unusual time dependence, so the focus here will be entirely on the measurements of the five-qubit device.
The experiments discussed here
probe events with long-range spatial correlation by implementing cycles during which every qubit was initialized, manipulated, and measured, and then selecting and counting events in which all five qubits exhibited errors on the same cycle with a relatively long recovery time.

Figure~\ref{fig:dicarlo_fig_4_plus_rate} presents data~\cite{dicarlo_2026_qubit_data}
that are shown in Fig.~4 of Ref.~\cite{dicarlo2026qubit}.
Fig.~\ref{fig:dicarlo_fig_4_plus_rate}(a), which plots the data very similarly to Fig.~4(a) of Ref.~\cite{dicarlo2026qubit}, shows
the cumulative number of five-qubit error events as a function of time in days after sample cooldown, while Fig.~\ref{fig:dicarlo_fig_4_plus_rate}(b)
shows the event rate (the ratio of the change in cumulative number of events to the increment of the acquisition time, smoothed over 10 successive time acquisitions) versus time after cooldown.
For more than twenty days after cooldown the sample displayed a rate of correlated events that is consistent with the results of other experiments probing correlated events~\cite{dicarlo2026qubit,mcewen2022resolving,PhysRevLett.133.240601,harrington2025synchronous}.
On day 26 a ``surge'' occurred, where the event rate increased sharply.
After the ``surge,'' the event rate decayed over about a day, and at times greater than 30 days the event rate was more than an order of magnitude smaller than the initial rate.
Figure~\ref{fig:dicarlo_fig_4_plus_rate}(b) shows the rate of correlated events per data acquisition hour versus time after cooldown, with the inset showing the average event rates before and after the ``surge.''
This rate has a large peak on about day 26, and then decreases to an average rate that is well below the rate before day 26.
The sharp rise and subsequent decrease in the event rate
was measured in multiple separate cooldowns of the five-qubit device in two different dilution refrigerators (though in the second dilution refrigerator the surge occurred about 12 hours after cooldown as opposed to 20 days and did not occur in every cooldown).
Supplemental Sec.~\ref{supp_sec:other_data_runs} presents similar plots for two other data runs on the same device, demonstrating the reproducibility of the behavior between cooldowns.
The event rates of correlated events before and after the ``surge"  for the three data runs are shown in Fig.~\ref{fig:dicarlo_fig_4_plus_rate}, Fig.~\ref{fig:dicarlo_fig_S10a}, and Fig.~\ref{fig:dicarlo_fig_S10b}.
The ratios of the pre/post surge rates are tabulated in Table~\ref{tab:surge-rate-ratios}.

Ref.~\cite{dicarlo2026qubit} also reports that the behavior changed and no ``surge" was observed after the wire bonding of
the five-qubit device was redone with the chip glued to the printed circuit board by applying GE varnish on the four corners of the chip. 
We argue below that this observation is consistent with our proposal that large strains near the silicon-metal interface play an important role in causing the ``surge''  and subsequent reduction of the event rate.

%\clearpage
{\it Consistency of experimental results with model of avalanches
of two-level systems (TLS)}:
Here we argue that the ``surge'' and subsequent reduction of the quasiparticle excitation rate measured by DiCarlo et al.~\cite{dicarlo2026qubit} can be understood naturally as a result of the excitation of quasiparticles by two-level systems (TLS)~\cite{Alase2025p22394}, with the ``surge'' being a signature of a transition of the TLS between a glassy phase (which may not be the result of a true glass transition but could exhibit slow kinetics because of large but not necessarily divergent energy barriers~\cite{snider2005absence}) and an ordered phase induced by large strains at the metal-silicon interface.

Our argument relies on previous theoretical~\cite{Yu1988p231,coppersmith1991frustrated,Carruzzo1994} and experimental~\cite{Salvino1994,rogge1996p3136} work on two-level systems (TLS), that are ubiquitous in disordered solids and are known to be a major source of qubit decoherence~\cite{muller2019towards}. 
TLS can be modeled as strain and electric dipoles that interact with each other via strain and electric fields~\cite{Yu1988p231,PhysRevB.104.134203}.
These features of the TLS system are also present in relaxor ferroelectrics~\cite{Cowley2011Relaxing}, which also have disordered arrangements of dipoles that interact via both electric and strain-mediated dipolar forces.
The electric polarization of relaxor ferroelectrics can be oriented by the application of an electric field.

% one column width version of figure with inset
\begin{figure}[!htbp]
    \centering
\includegraphics[width=0.48\textwidth]{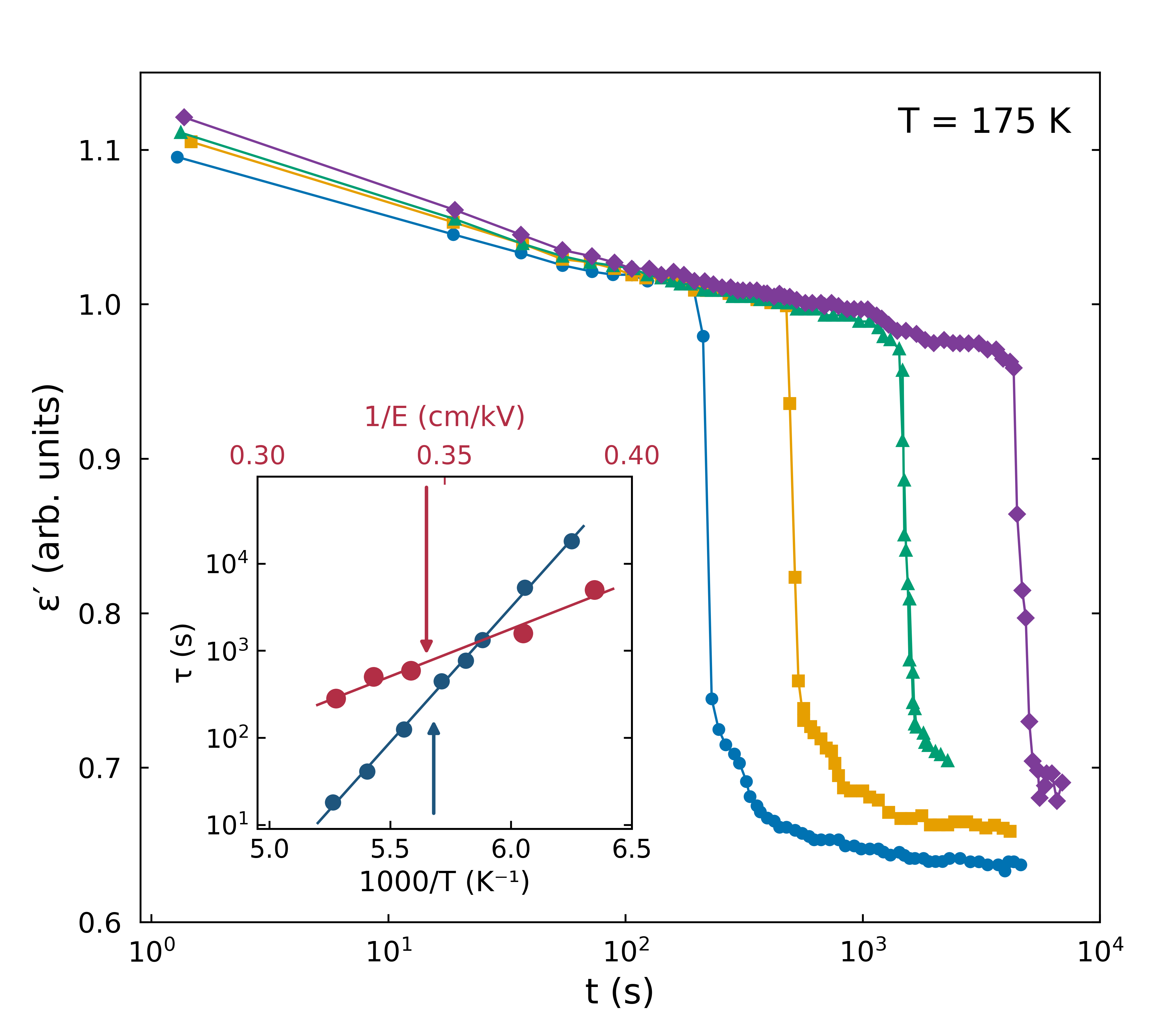}
\vskip -.4cm
\caption{Data from Ref.~\cite{Colla1995} digitized using WebPlotDigitizer (https://automeris.io/pwd/), showing the delayed and relatively sharp onset of the transition to the ferroelectric phase of the relaxor ferroelectric PMN at 175 K as a function of time after application of an electric field $E$. Main panel: Normalized real part of the dielectric permittivity versus after $E$ is switched on, for (from left to right) $E = 3.1$, $2.9$, $2.7$, and $2.5$ kV/cm. Inset: Semilog plot of the switching time $\tau$ versus $1/E$ (top x-axis) and inverse temperature (bottom x-axis).
The relevant x-axes for each data set is indicated by arrows.
The data are consistent with $\ln \tau \propto 1/E$ and $\ln \tau \propto 1/T$.}
\label{fig:colla_data}
\end{figure}

Fig.~\ref{fig:colla_data} shows data from a key experiment~\cite{Colla1995} in which the dielectric permittivity of the relaxor ferroelectric ${\rm PbMg_{1/3}Nb_{2/3}O_3}$ (PMN) is plotted versus time after an electric field is switched on.
This time dependence is similar
to the behavior of the plot of cumulative events versus time from cool down in Fig.~\ref{fig:dicarlo_fig_4_plus_rate}(a): The permittivity changes relatively suddenly after a long period of slow variation.
Moreover, as shown in Fig.~\ref{fig:colla_data}(b), the time delay between the application of the field and the growth of ferroelectric polarization can be extremely long, since it depends exponentially on the inverse of the temperature and on the inverse of the strength of the applied electric field~\cite{Colla1995,chanan2026fieldinduced}.
Theoretical work to explain these observations in relaxor ferroelectrics~\cite{qian1996phenomenological,manley2016giant,guzman2013paraelectric,PhysRevB.57.11204,PhysRevB.67.094110,PhysRevB.57.11204}, discussed in Supplemental Sec.~\ref{supp_sec:delay_relaxor_ferroelectrics}, focuses on the combination of quenched disorder and long-range frustrated interactions between degrees of freedom that are both strain and electric dipoles.
Because TLS in disordered materials share these traits, we propose that the TLS system exhibits similar behavior, with a large
uniaxial strain field playing the same role for TLS's that the applied electric field plays for a relaxor ferroelectric.
\\
\\
{\it Large-scale correlated errors can be caused by avalanches of interacting TLS}.
Here we argue that the long-range correlated events corresponding to quasiparticle generation in superconducting quantum processors are caused by avalanches of two-level systems (TLS).
Excitation of quasiparticles is expected because TLS transitions can excite phonons that in turn generate quasiparticles~\cite{KaplanPhysRevB.14.4854}, and in addition TLS can  cause sudden changes in the chemical potential that cause quasiparticle pairs to be produced~\cite{Alase2025p22394}.
Long-range correlated events can occur because of the strong interactions between the TLS~\cite{Yu1988p231}: a transition of one TLS can induce another TLS 
to flip, etc.
Strongly interacting TLS may freeze into a nonequilibrium configuration at relatively high temperatures~\cite{Yu1988p231} that are far from thermal equilibrium, so that an avalanche may release enough energy to break Cooper pairs.
We propose that after the initiation of an avalanche, the strong interactions between the TLS cause other TLS to 
make transitions, creating an avalanche that lasts until the configuration has rearranged to the point that no further TLS can be excited and the avalanche stops~\cite{korchinski2025thermal}.
\\
\\
%\clearpage
\noindent
{\it Evidence that strain plays an important role in the transition:}
We propose that strain plays a critical role in the appearance of
the ``surge'' and subsequent reduction in the quasiparticle generation rate because large strains in the silicon near the NbTiN--silicon interface drive an ordering transition of the TLS between a glassy, spatially disordered phase that is susceptible to large-scale avalanches and an ordered phase that is less susceptible to large-scale reorientations.
The ``surge'' is the signature of the phase transition, while the lower rate of quasiparticle production after the surge corresponds to the phase where TLS have a lower susceptibility to large-scale avalanches.
We note that NbTiN films tend to be more highly stressed~\cite{iosad1999optimization} than films made of other metals used for qubits such as Al~\cite{Kim1998AlStress}, so
the device measured in Ref.~\cite{dicarlo2026qubit} discussed above is likely to be highly strained.
As discussed in Refs.~\cite{Yu1988p231,PhysRevLett.124.075902,PhysRevB.104.134203} and illustrated in Fig.~\ref{fig:strain_dipole}, TLS are strain dipoles.
Therefore, the large strain at the metal-silicon interface acts as an ordering field for the TLS in a fashion analogous to ordering induced when an electric field is applied to electric dipoles.

The stresses present at the interface between the NbTiN film and the silicon substrate arise both from the deposition of the NbTiN film and from differential thermal contraction of the silicon substrate and the NbTiN metal film during cooling.
The stresses resulting from film growth can be tuned by changing the growth conditions, though they can be several GPa~\cite{iosad1999optimization}.
In addition the differential thermal contraction of the silicon and NbTiN contributes of order 0.5~GPa to the interfacial stress~\cite{rubenbauer2026niobium}.
\begin{figure*}[!htbp]
    \centering
    \includegraphics[width=0.96\linewidth]{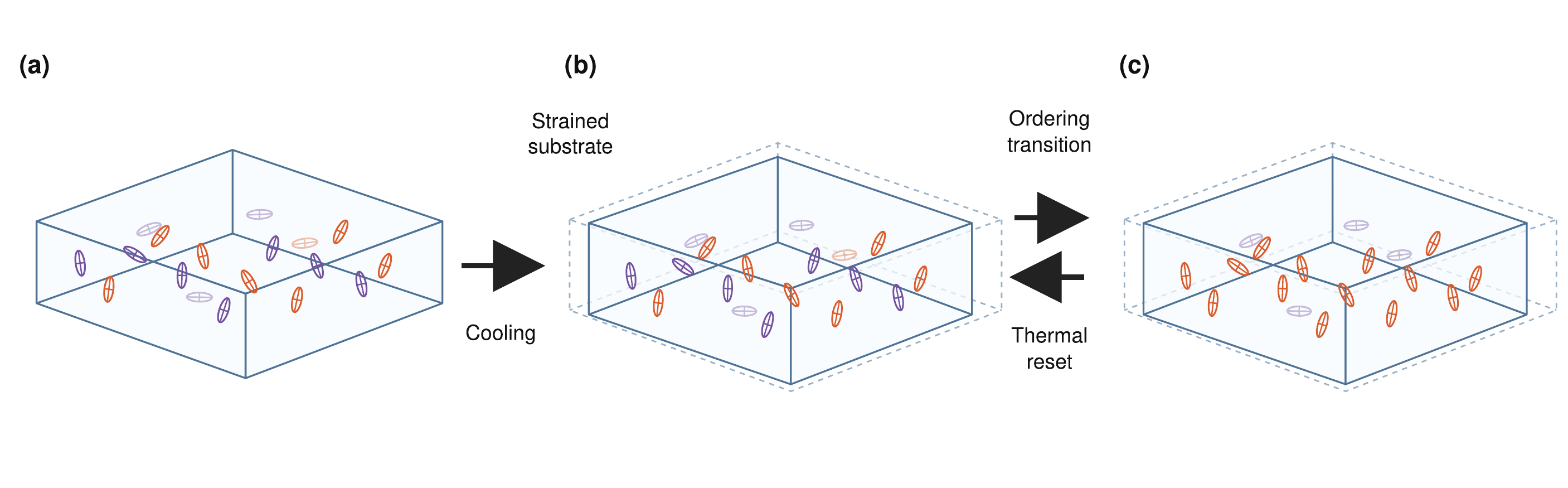}
    \vskip -1.0cm
    \caption{Schematic of TLS ordering induced by uniform strain. 
    The ellipsoids represent the orientation and magnitude of the strain dipoles, with the orange and purple colors indicating the state each dipole is in, with orange denoting the TLS state that has lower energy when the substrate is highly strained. (The representation of strain dipoles is discussed further in Fig.~\ref{fig:strain_dipole}.)
    a) The interface between the metal and the silicon contains a large number of TLS that are in a glassy state because of random environments and interactions between the dipoles; b) cooling the device from the deposition temperature to mK temperatures creates additional biaxial strain in the substrate and also makes the ordered state more favorable by reducing the entropic contribution to the free energy, but the configuration remains disordered; c) after a substantial time delay, the large strain at the NbTiN-Si interface causes the TLS strain dipoles to order.  Increasing the temperature to 4~K causes the dipoles to go back into a disordered state.  Ref.~\cite{dicarlo2026qubit} repeated the thermal reset sequence several times.}
    \label{fig:strain_dipole_ordering}
\end{figure*}

We hypothesize that the strength of the ordering field acting on the TLS is proportional to the strain in the silicon at the silicon-metal interface.
This hypothesis is reasonable because the stress on the silicon is maintained by the silicon bonds, but the TLS degree of freedom involves a charge that moves between two ``holes" in the Si lattice, as illustrated in Fig.~\ref{fig:strain_dipole}. 

A strain-induced ordering field on the TLS provides a natural explanation for the experimental observation that the ``surge'' was not observed after the corners of the chip were glued to the printed circuit board (PCB).
As described in Supplemental Sec.~\ref{supp_sec:strain}, the strain at the top of the silicon for a given interface stress is at least four times larger when the silicon is free to bend than when it is constrained to distort only in-plane~\cite{freund_suresh_2003,Timoshenko1925Analysis,doitpoms_coating_mechanics}.
The sum of the bending strain and compressive strain at the top of the silicon for a wafer that is free to bend is
\begin{equation}
\left | \epsilon \right |
=\frac{4\sigma_fT_f}{M_sT_s}
~,
\label{eq:compressive_plus_bending_strain}
\end{equation}
where $\sigma_f$ is the stress in the NbTiN film, $M_s$ is the biaxial modulus ($M_s=E_s/(1-\mu_s)$, with $E_s$ the bulk modulus and $\mu_u$ the Poisson ratio of the substrate),
$T_s$ is the substrate thickness, and $T_f$ is film thickness. Using the parameters appropriate for the experiments in Ref.~\cite{dicarlo2026qubit} (NbTiN film thickness of 200~nm, Si substrate thickness of $525~\mu$, stress during growth of about 3~GPa~\cite{iosad1999optimization}, stress from differential thermal contraction of about 0.25~GPa~\cite{rubenbauer2026niobium}) yields a strain at the interface of approximately $2.5 \times 10^{-5}$. 
(In addition, local strains are likely to be much larger than the average strain because of disorder at the interface.) 
This value is four times larger than the strain in a wafer that is free to compress but not bend.
If the corners of the wafer are glued down, then the strain is reduced even further because the force from the film and from the glue are equal and opposite.
Therefore, the strain at the metal-silicon interface from a given film stress is markedly reduced when the corners of a silicon wafer are glued down. 
\\
\\
\noindent
{\em Evidence that TLS mediate the initiation of correlated events by gamma rays and possibly cosmic rays:}
In Ref.~\cite{dicarlo2026qubit}
the rate of correlated error events after the ``surge" is much lower than before it.
As pointed out in Ref.~\cite{dicarlo2026qubit}, this observation is notable because the rate of events before the surge is consistent with rates found by other groups~\cite{harrington2025synchronous,mcewen2022resolving,PhysRevLett.133.240601}, and that rate is consistent with measured fluxes of cosmic rays and gamma rays~\cite{harrington2025synchronous,li2025cosmic}.
Since the rate after the ``surge'' is an order of magnitude smaller than before it (see Fig.~\ref{fig:dicarlo_fig_4_plus_rate}), the event rate after the surge is substantially smaller than is consistent with the flux of gamma rays and cosmic rays.
Since the rate at which cosmic and gamma rays are incident on the sample is essentially time-dependent,
cosmic and gamma rays must be less effective in inducing correlated events after the surge than before it.

To explain this behavior, we hypothesize that TLS avalanches play a crucial role in facilitating large-scale events.
Whether a TLS transition induced by a gamma or cosmic ray initiates a large avalanche depends on whether the TLS are in the glassy phase or in the ordered phase.
So while the rate of cosmic and gamma ray collisions is not different after the phase transition to the ordered phase has occurred, the number of large-scale events that result from the collisions can decrease. 

There is experimental evidence that incident gamma rays excite TLS transitions~\cite{thorbeck2023two} and some of these transitions may trigger TLS avalanches that produce large-scale events.
Measurements indicate that 17\% (83\%) of the events are initiated by cosmic (gamma) rays~\cite{Cardani2023Disentangling,harrington2025synchronous}, 
so if the ratio of rates before and after the surge indeed exceeds an order of magnitude, then this indicates that TLS mediate the correlated events from both sources.
However, the experimental uncertainties are too large to conclude that cosmic as well as gamma ray events are mediated by TLS.

We note that an experiment in which both cosmic rays and gamma rays were essentially eliminated yielded a number of correlated events that was significantly reduced, but nonetheless a factor of seven more than expected~\cite{Bratrud2025Measurement}, and 
Ref.~\cite{yelton2025correlated} measures large-scale correlated events that are not associated with cosmic or gamma rays.  
We propose that 
these unexplained events arise from TLS avalanches that are initiated via 
phonon-assisted tunneling of TLS~\cite{korchinski2025thermal,zippelius2023emergent}. 
These types of TLS avalanches can be distinguished from events arising from strains from adhesives~\cite{yelton2025correlated} by measuring samples that are not glued to PCBs. 

We note that applying large strains can greatly increase the quality factor of mechanical oscillators~\cite{Southworth2009Stress,engelsen2024ultrahigh}.
It has been proposed that this behavior arises because of changes in the properties of TLS~\cite{Carruzzo1994}, but large increases in oscillator quality factors can also arise from dissipation dilution~\cite{Saulson1990,engelsen2024ultrahigh}, where the stress increases the resonant frequency enormously while keeping the dissipation relatively unchanged. The fact that the correlated error rates change by orders of magnitude while the sample is undisturbed is
strong evidence that dissipation dilution is not relevant to the observation of correlated errors in Ref.~\cite{dicarlo2026qubit}.

In Ref.~\cite{dicarlo2026qubit} increasing the temperature to 4~K caused the device to reset.
Resetting could be caused by decreased stress from differential thermal contraction.
However, the thermal expansions of both NbTiN and Si between 0 and 4~K are very small.
The low resetting temperature implies that the sample was poised very near the phase transition, and the reset could arise because the entropy of the glassy phase is higher than that of the ordered phase.
Further theoretical and experimental investigations of this question are warranted.

\vskip .2cm
\noindent
{\it Experimental tests:} 
If the ``surge'' and subsequent decrease in the rate of large-scale events indeed arise from a strain-driven ordering phase transition of TLS, then the low-rate (ordered) phase can be reached more reliably by increasing the strain in the silicon at the metal-silicon interface.
This strain can be increased 
by adjusting the NbTiN deposition conditions~\cite{iosad1999optimization} and by increasing the NbTiN thickness and/or decreasing the Si thickness (see Eq.~\ref{eq:compressive_plus_bending_strain}).
Once the ordered phase is achieved, then it would be possible to test whether the rate of correlated events is substantially less than the rate of cosmic and gamma ray impacts using the methods of Refs.~\cite{li2025cosmic,yelton2025correlated,harrington2025synchronous,Bratrud2025Measurement}.
Moreover, if the remaining events are indeed due to TLS avalanches triggered by thermal excitation or phonon-assisted tunneling, then the resulting event rate should decay slowly with time~\cite{korchinski2025thermal,zippelius2023emergent}.

If another sample is found that exhibits the ``surge,'' 
then it will be possible to test the expectations that the time between cooldown and the onset of the ``surge'' will depend exponentially on the inverse of both the temperature and the magnitude of the electric field~\cite{Colla1995}.
Inducing the ``surge'' behavior reliably in new devices is challenging because tuning large strains {\em in situ} is difficult. 
However, 
because TLS are electric as well as strain dipoles~\cite{Yu1988p231,PhysRevB.91.014201}, it is possible that a large electric field perpendicular to the metal-substrate interface could be used to tune the TLS through the ordering transition. 

\vskip .2cm
\noindent
{\it Discussion:}
Repeatable experimental observation that rates of large-scale decoherence events can systematically increase and decrease by orders of magnitude for fixed experimental conditions~\cite{dicarlo2026qubit} is inconsistent with a mechanism in which essentially all cosmic rays and gamma radiation incident on the wafer cause large-scale correlated events.
We propose here that TLS avalanches are a critical ingredient in the process by which cosmic and gamma ray impacts generate non-equilibrium quasiparticle bursts. 
The hypothesis is that TLS ordering suppresses large-scale TLS avalanches and thus, reduce the rate at which cosmic and gamma ray produce large-scale decoherence events. 
Recent experiments~\cite{dicarlo2026qubit} are consistent with a scenario where
at early times, the TLS are in a glassy state, and impacts from gamma rays and cosmic rays initiate avalanches that extend over large distances but eventually peter out.
After an extended time delay, the TLS configuration rearranges substantially, transitioning to an orientationally ordered phase that does not sustain large-scale avalanches.
In this phase the rate of long-range correlated events becomes markedly smaller than the rate of cosmic ray and gamma ray impacts.
A delayed phase transition
similar to the proposed TLS ordering scenario has been measured in relaxor ferroelectrics, another system in which strain and electric dipoles interact in the presence of disorder, after an electric field is applied~\cite{Colla1995}.
If this scenario is correct, then the rate of large-scale correlated events could be reduced substantially by engineering the device to maximize silicon strain at the metal-silicon interface.

\vskip .1cm
\noindent
{\it Acknowledgements} 
The authors acknowledge the use of ChatGPT during the construction of all the figures, of Table S1, and also for the strain calculations in Sec.~\ref{supp_sec:strain}.
The authors acknowledge useful correspondence with Leo di Carlo, Ruggero di Carlo, Jonathan Cripe, Eugene Colla, and Michael Weissman.
S.N.C.\ acknowledges support from the U.S.\ Army Research Office under Award Nos.\ W911NF-23-1-0110 and W911NF-25-1-0247, and by Google Asia Pacific Pte.\ Ltd.  
M.C.C.\ acknowledges support from a UNSW Scientia Fellowship and an Australian Research Council Discovery Early Career Research Fellowship (Grant No.\ DE240100590). 
C.C.Y.\ acknowledges support from the U.S. Army Research Office in collaboration with the Laboratory for Physical Sciences (Grant No.\ W911NF24C0001).
The views and conclusions contained in this document are those of the authors and should not be interpreted as representing the official policies, either expressed or implied, of the Army Research Office or the U.S.\ Government. The U.S.\ Government is authorized to reproduce and distribute reprints for Government purposes notwithstanding any copyright notation herein.

\vskip .2cm
\noindent
\textit{Data Availability:}
The computer codes used to construct the figures in this manuscript are available at https://doi.org/10.5281/zenodo.24640118.

\newpage

% BIBLIOGRAPHY HERE 
\bibliography{main}
% Produces the bibliography via BibTeX.

% =====================================================================
% SUPPLEMENTAL MATERIAL
% =====================================================================

\clearpage

\widetext
\begin{center}
\textbf{\large Supplemental Material for: ``Anomalous time-dependence of large-scale quasiparticle creation events in
superconductors: Evidence for two-level system avalanches''}
\end{center}

\appendix
\renewcommand{\appendixname}{Supplemental Section}

% Reset counters
\setcounter{equation}{0}
\setcounter{figure}{0}
\setcounter{table}{0}
\setcounter{page}{1}
\setcounter{section}{0}

% Add 'S' prefix to numbering
\renewcommand{\theequation}{S\arabic{equation}}
\renewcommand{\thefigure}{S\arabic{figure}}
\renewcommand{\thetable}{S\arabic{table}}
\renewcommand{\thesection}{S\arabic{section}}

% --- CRITICAL FIX FOR REVTEX SECTION LABELING ---
\makeatletter
\renewcommand{\@seccntformat}[1]{%
  \csname the#1\endcsname.\quad % Adds a dot and space after 'S1' (e.g., "S1. Plots of data...")
}
\makeatletter

\vskip -0.0cm
\begin{figure}[!htbp]
\centering
\vskip -0.3cm
\includegraphics[width=\linewidth]{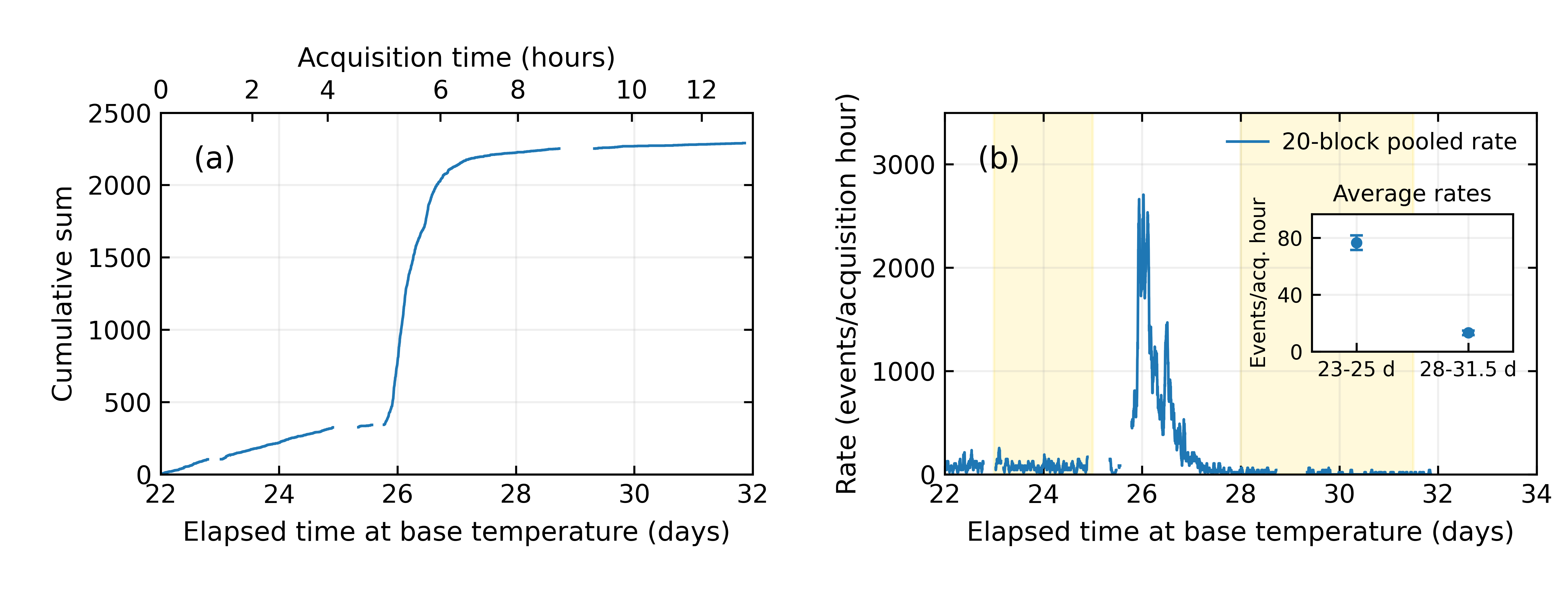}
  \vskip -.4cm
  \caption{(a): Plot of data from Ref.~\cite{dicarlo2026qubit}, Fig.~S10(a), showing the cumulative number of long-range correlated events versus the elapsed time at base temperature (bottom axis) and versus data acquisition time (top axis).  A ``surge'' in correlated error events and subsequent reduction in correlated error event rate similar to that shown in the main text is evident.
  This panel replots the data~\cite{dicarlo_2026_qubit_data} shown in Fig.~S10(a) of Ref.~\cite{dicarlo2026qubit}.
  (b) Event rate calculated in sliding windows of 20 acquisition blocks by dividing the total number of events in each window by its total acquisition time. Each block contains 400 circuit shots and contributes 8.448 seconds of acquisition exposure. This procedure is equivalent to a 10-point moving average of the rates of the individual blocks.
Windows do not span wall-clock gaps longer than 600 seconds.  This panel demonstrates that the event rate near the ``surge'' changes by orders of magnitude, consistent with a possible phase transition.
  (b) Inset: Average rate of long-range correlated events before and after the ``surge.''
  Average of the event rate over the time intervals shaded in the main panel.
The rate of correlated events is much lower after the ``surge" ($13.08 \pm 1.68$ events/acquisition hour) than before it ($76.5 \pm 5.1$ events/acquisition hour).
\label{fig:dicarlo_fig_S10a}
  } %end caption
\end{figure}

\vskip -0.0cm
\begin{figure}[!htbp]
\centering
\vskip -0.3cm
  \includegraphics[width=\linewidth]{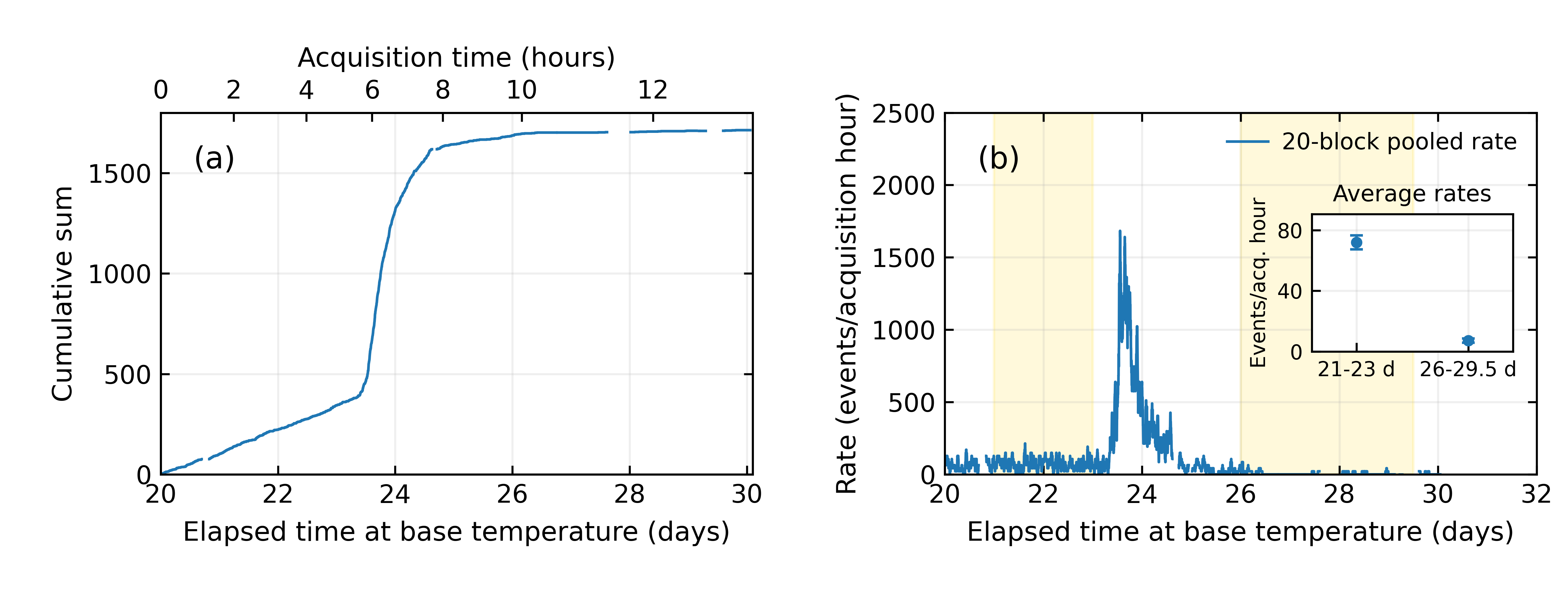}
  \vskip -.4cm
  \caption{(a): Plot of data from Ref.~\cite{dicarlo2026qubit}, Fig.~S10(b), showing the cumulative number of long-range correlated events versus elapsed time at base temperature (bottom axis) and versus data acquisition time (top axis).  Acquisition time is the summed duration of the retained measurement blocks, including acquisition overhead but excluding waiting time between acquisitions. 
  A ``surge'' in correlated error events and subsequent reduction in correlated error event rate similar to that shown in Fig.~\ref{fig:dicarlo_fig_4_plus_rate} in the main text and Fig.~\ref{fig:dicarlo_fig_S10a} is evident.
  This panel is a replot of the data~\cite{dicarlo_2026_qubit_data} shown in Fig.~S10(b) of Ref.~\cite{dicarlo2026qubit}.
  (b) Main panel: Event rate calculated in sliding windows of 10 acquisition blocks by dividing the total number of events in each window by its total acquisition time. Each block contains 400 circuit shots and contributes 8.448 seconds of acquisition exposure. This procedure is equivalent to a 10-point moving average of the rates of the individual blocks.
Windows do not span wall-clock gaps longer than 600 seconds.
The event rate near the ``surge'' changes by orders of magnitude, consistent with a possible phase transition.
  (b) Inset: Average of the event rate over the time intervals shaded in the main panel.
The rate of correlated events is much lower after the ``surge" ($7.10 \pm 1.45$ events/acquisition hour) than before it ($72.0 \pm 4.6$ events/acquisition hour).
\label{fig:dicarlo_fig_S10b}
  } %end caption
\end{figure}

\section{Plots of data from two other cooldowns reported by DiCarlo et al.~\cite{dicarlo2026qubit} and table of the ratios of event rates before and after the ``surge" for three cooldowns}
\label{supp_sec:other_data_runs}
%\clearpage
This section shows data from two other cooldowns of the five-qubit device measured in Ref.~\cite{dicarlo2026qubit}.
Figs.~\ref{fig:dicarlo_fig_S10a} and~\ref{fig:dicarlo_fig_S10b} show the data of the cumulative number of events plotted versus time, as well as a plot of the rate of long-range correlated events obtained by numerical differentiation of the data of cumulative events with respect to acquisition time. These plots are similar to Fig.~\ref{fig:dicarlo_fig_4_plus_rate} in the main text.

Fig.~\ref{fig:dicarlo_fig_S10a}(a) shows the data shown in Fig.~S9a of~\cite{dicarlo2026qubit}, while Fig.~\ref{fig:dicarlo_fig_S10a}(b) is a plot of the rate of correlated events obtained by numerical differentiation and numerical smoothing of the cumulative data shown in Fig.~\ref{fig:dicarlo_fig_S10a}(a).
We also present in Fig.~\ref{fig:dicarlo_fig_S10b} the data shown in Fig.~S10(b) of Ref.~\cite{dicarlo2026qubit} from a third cooldown, again replotting both the measurements of the cumulative event count versus the time from cooldown from Ref.~\cite{dicarlo2026qubit} and a smoothed numerical derivative of the cumulative event count with respect to the acquisition time.
The similarity of the data from the three different cooldowns is evidence that the behavior is reproducible and depends on the elapsed time at base temperature, so the behavior is arising from the physics of the device.
%\clearpage

Finally, we present in Table~\ref{tab:surge-rate-ratios} the ratio of the event rates before and after the surge for all three cooldowns shown in this paper as well as the ratios of these rates.
The time periods over which the before and after averages were taken are shaded in yellow on the relevant figures (Figs.~\ref{fig:dicarlo_fig_4_plus_rate}, \ref{fig:dicarlo_fig_S10a}, and \ref{fig:dicarlo_fig_S10b}).
The ratio of the event rate before and after the surge for the three cooldowns are found to be $14.8 \pm 3.6$, $5.85 \pm 0.85$, and $10.1 \pm 2.2$.

\begin{table*}[t]
\centering
\begingroup
\small
\renewcommand{\arraystretch}{1.25}
\setlength{\tabcolsep}{5pt}
\begin{tabular*}{\textwidth}{@{\extracolsep{\fill}}lccccc@{}}
\hline\hline
Run (Figure) & \multicolumn{2}{c}{Before surge}
 & \multicolumn{2}{c}{After surge} & Rate ratio \\
 & Days & $r_{\rm before}$ & Days & $r_{\rm after}$
 & $r_{\rm before}/r_{\rm after}$ \\
\hline
1 (1) & 24--26 & $66.7\pm5.5$ & 31--36 & $4.51\pm1.03$ & $14.8\pm3.6$ \\
2 (S1) & 23--25 & $76.5\pm5.1$ & 28--31.5 & $13.08\pm1.68$ & $5.85\pm0.85$ \\
3 (S2) & 21--23 & $72.0\pm4.6$ & 26--29.5 & $7.10\pm1.45$ & $10.1\pm2.2$ \\
\hline\hline
\end{tabular*}
\endgroup
\caption{Event rates before and after the ``surge'' for the three cooldowns shown in Fig.~\ref{fig:dicarlo_fig_4_plus_rate}, Fig.~\ref{fig:dicarlo_fig_S10a}, and Fig.~\ref{fig:dicarlo_fig_S10b}. 
Rates are in events
per acquisition hour, days denote elapsed time at base temperature, and the
time windows correspond to the regions shaded in yellow on the plots in the figures.
Each rate is calculated as $r=N/T$,
where $N$ is the total event count during the acquisition window and $T$ is the total acquisition
exposure in that interval, in hours. Symmetric error bars are estimated
one-standard-deviation Poisson counting uncertainties,
$\sigma_r=\sqrt{N}/T$. For the ratio $R=r_{\rm before}/r_{\rm after}$.
The uncertainties of the $R$'s were obtained by
independent-error propagation,
$\sigma_R=R\sqrt{(\sigma_{\mathrm{before}}/r_{\mathrm{before}})^2+
(\sigma_{\mathrm{after}}/r_{\mathrm{after}})^2}$.
}
\label{tab:surge-rate-ratios}
\end{table*}

\section{Relationship between interacting TLS and relaxor ferroelectrics and discussion of delayed field-induced transitions}
\label{supp_sec:delay_relaxor_ferroelectrics}
Our work depends on the fact that metal films sputtered onto silicon substrates are known to have a highly disordered layer near the silicon-metal interface that contain two-level systems~\cite{Martinis2005Decoherence,Bruno2015Reducing,Calusine2018Analysis,muller2019towards}.
Two-level systems (TLS) in disordered solids typically have strain dipole moments as well electric dipole moments~\cite{Yu1988p231}.
We adopt the picture of Yu and Leggett~\cite{Yu1988p231} that posits that the TLS interact strongly via dipolar forces and, because they are in random environments, are also subject to quenched disorder.
While the interactions of TLS that are active at low temperatures is modest~\cite{PhysRevB.91.014201}, there is strong evidence that there is a larger density of excitations that freeze out between 3 and 10~K~\cite{Yu1987Thermal}.
We hypothesize that the frozen-out excitations are in a glassy state, and like other glassy systems, the system is prone to avalanche dynamics~\cite{zippelius2023emergent,Shang2020Elastic,korchinski2025thermal}.
The excitations that freeze into a glassy state at a relatively high temperature (of order 10~K)~\cite{Yu1988p231,Yu1987Thermal,Yu2021TLS} are far from thermal equilibrium, so their avalanches can release energy significantly greater than $2\Delta$, where $\Delta$ is the superconducting gap. 
Therefore, these TLS avalanches can create quasiparticle pairs, either via TLS-phonon coupling~\cite{KaplanPhysRevB.14.4854} or via TLS-induced shifts of the chemical potential~\cite{Alase2025p22394}.

The physical ingredients of strain and electric dipoles in the presence of quenched disorder are also present in relaxor ferroelectrics, which are disordered ferroelectric materials that have important applications in sensors, actuators, transducers, and energy storage devices~\cite{manley2016giant,li2025ferroelectric,anju2022inorganic}.
As discussed in the main text, measurements of the dielectric response of relaxor ferroelectrics to the application of a strong electric field display a delayed phase transition, where the delay time scales exponentially with both the inverse temperature and the inverse electric field~\cite{Colla1995,colla1996field}.
Theoretical models of relaxor ferroelectrics based on the frustrated interactions, random environments, and coupling between electric and elastic degrees of freedom reproduce many features of their properties~\cite{guzman2013paraelectric,pirc2012compressible,manley2016giant,PhysRevB.67.094110,Colla2014,chanan2026fieldinduced,PhysRevB.57.11204} and in particular lead to 
a time of response to application of an electric field that scales exponentially with the inverse of the temperature and with the inverse of the field.
While some of these models incorporate features not present in the interacting TLS system, such as having the orientation of the dipoles be a dynamic variable~\cite{pirc2012compressible,PhysRevB.67.094110}, the cited references present substantial evidence that the combination of frustrated interactions and quenched random fields, together with the long-range nature of elastic forces, lead to slow transition dynamics.

A striking feature of the experiments reported in Ref.~\cite{dicarlo2026qubit} is the relatively sudden onset of the ``surge" in the quasiparticle creation rate after the device is held at base temperature, which we associate here with the onset of the ordering of the TLS induced by the large strain field.
While we have not found a comprehensive theoretical explanation of the sharp onset of the ferroelectric phase transition~\cite{Colla1995} in relaxor ferroelectrics,
experiments reporting delayed and sudden onset of a transition from a paraelectric to a ferroelectric state in ${\rm BaTiO_3}$~\cite{mcwhan1985time,PhysRevB.32.1866}
have been successfully modeled 
by focussing on the effects of long-range strains in the material~\cite{PhysRevLett.57.2415,PhysRevA.39.3672}.
The key point is that the free energy cost of making a droplet of the ordered phase is higher than expected naively because the energy cost arising from the strains in the system.
Refs.~\cite{PhysRevLett.57.2415,PhysRevA.39.3672} focus on the development of ferroelectric order starting in a paraelectric state when the electric field is increased suddenly, while for TLS we posit that the ordering is a large strain field induced by the difference in thermal contraction of the silicon substrate and the NbTiN metal.
The dipoles have highly frustrated long-range in-plane interactions and they are in random environments that act as local random fields, so they are not expected to align in the absence of strain. 
However, if the silicon substrate is highly strained, 
because the TLS are strain dipoles~\cite{Yu1988p231}, they will be subject to an ordering field.
After the strain field is increased (relatively) suddenly by cooling, if the strain field is large enough, then the dipoles will orient along the field.
It is plausible that large energy barriers must be surmounted to achieve the large configurational changes required to reach the oriented phase.

\section{Strain in the silicon substrate before and after gluing the chip to the printed circuit board}
\label{supp_sec:strain}
The methods for calculation of the strain in the substrate by a stressed thin film are well-established~\cite{freund_suresh_2003}.
ChatGPT-5.6 Luna Extra High was used to apply these methods to the specific case of a NbTiN film on a Si substrate both when the silicon is free to bend and when it is constrained by having its corners glued down. 

The prompt used was:
``I have a silicon wafer of thickness 525 microns with a NbTiN film with thickness 200 nm deposited on top. The NbTiN film is stressed both because of stress from the deposition process and from differential thermal contraction. Assume the deposition was at room temperature and measurement is at 0K. Please calculate the strain at the top of the silicon (in the silicon) for a deposition stress of 2 GPa when (a) the silicon wafer is free to bend and (b) when the silicon is restrained so that it cannot bend, and (c) when the corners of the silicon wafer are glued down so that it cannot bend and it also cannot move in-plane. Thanks.''  The rest of this section is the ChatGPT output.
\\

We consider a NbTiN film of thickness \(T_f\) deposited on the top surface
of a silicon wafer of thickness \(T_s\).  The film is assumed to be
stress-free with respect to thermal effects at the deposition temperature
\(T_R\), taken here to be room temperature.  The measurement temperature is
\(T_L=0\,\mathrm{K}\).  Positive stress and strain denote tension.

The deposition stress is assumed to be tensile.  We denote it by
\(\sigma_{\mathrm{dep}}>0\).  The additional stress generated by differential
thermal contraction is denoted by \(\sigma_{\mathrm{th}}>0\).  The total
tensile stress in the film at low temperature is therefore

\begin{equation}
\sigma_f
=
\sigma_{\mathrm{dep}}+\sigma_{\mathrm{th}}.
\label{eq:total_film_stress}
\end{equation}

The thermal contribution can be written in terms of the integrated
difference between the thermal-expansion coefficients of NbTiN and silicon:

\begin{equation}
\sigma_{\mathrm{th}}
=
M_f\Delta\epsilon_{\mathrm{th}},
\end{equation}

where \(M_f\) is the biaxial modulus of the film and

\begin{equation}
\Delta\epsilon_{\mathrm{th}}
=
\int_{T_L}^{T_R}
\left[
\alpha_{\mathrm{NbTiN}}(T)
-
\alpha_{\mathrm{Si}}(T)
\right],dT.
\label{eq:thermal_mismatch}
\end{equation}

Here, \(\alpha_{\mathrm{NbTiN}}\) and \(\alpha_{\mathrm{Si}}\) are the
linear thermal-expansion coefficients.  The sign convention in
Eq.~\ref{eq:thermal_mismatch} is chosen so that
\(\Delta\epsilon_{\mathrm{th}}>0\) when NbTiN contracts more than silicon
during cooling.  In that case the NbTiN film is left in tensile stress and
the silicon immediately beneath the film is compressed.

Direct absolute measurements of the thermal expansion of NbTiN extending
to \(0\,\mathrm{K}\) are limited.  However, Rubenbauer~\emph{et al.}
measured the tensile stress of sputtered NbTiN nanostructures from room
temperature to \(13\,\mathrm{K}\), observing an increase from approximately
\(0.56\,\mathrm{GPa}\) to \(0.81\,\mathrm{GPa}\).  
They attributed this
increase to the difference between the thermal-expansion coefficients of
NbTiN and the silicon substrate \cite{rubenbauer2026niobium}.  We therefore use

\begin{equation}
\sigma_{\mathrm{th}}
\simeq
0.25\,\mathrm{GPa}
\end{equation}

as an estimate of the thermal-mismatch stress accumulated between room
temperature and \(0\,\mathrm{K}\).  This approximation assumes that the
additional contribution between \(13\,\mathrm{K}\) and \(0\,\mathrm{K}\) is
small compared with the uncertainty in the NbTiN thermal-expansion data.

For a (100)-oriented silicon wafer, the in-plane biaxial modulus is

\begin{equation}
M_s
=
C_{11}+C_{12}
-
\frac{2C_{12}^{\,2}}{C_{11}},
\label{eq:silicon_biaxial_modulus}
\end{equation}

where \(C_{11}\) and \(C_{12}\) are the cubic elastic constants of silicon
\cite{Wortman1965}.  The results below use the thin-film limit
\(T_f\ll T_s\).  In this limit, the force per unit width exerted by the film
is

\begin{equation}
N_f=\sigma_f T_f.
\label{eq:film_force}
\end{equation}

\subsection{Silicon wafer free to bend}

Let \(z=0\) be the mid-plane of the silicon substrate, with positive \(z\)
directed toward the film.  In the absence of external force and moment, the
in-plane strain in the silicon can be written as

\begin{equation}
\epsilon_s(z)=\bar{\epsilon}_s+\kappa z,
\label{eq:substrate_strain_profile}
\end{equation}

where \(\bar{\epsilon}_s\) is the strain at the substrate mid-plane and
\(\kappa\) is the curvature.

Force balance gives

\begin{equation}
M_s T_s\bar{\epsilon}_s=-N_f,
\end{equation}

and moment balance gives

\begin{equation}
M_s\left(\frac{T_s^3}{12}\right)\kappa
=
-\frac{N_fT_s}{2}.
\end{equation}

Consequently,

\begin{equation}
\bar{\epsilon}_s
=
-\frac{N_f}{M_sT_s},
\qquad
\kappa
=
-\frac{6N_f}{M_sT_s^2}.
\end{equation}

The top surface of the silicon is located at \(z=T_s/2\).  Its
film-induced strain is therefore

\begin{equation}
\epsilon_{s,\mathrm{top}}^{\mathrm{bend}}
=
\bar{\epsilon}_s+\kappa\frac{T_s}{2}
=
-\frac{4N_f}{M_sT_s}.
\label{eq:free_bending_strain}
\end{equation}

Using Eq.~\ref{eq:film_force}, this becomes

\begin{equation}
\boxed{
\epsilon_{s,\mathrm{top}}^{\mathrm{bend}}
=
-\frac{4\sigma_fT_f}{M_sT_s}
}.
\end{equation}

The negative sign indicates compression in the silicon immediately below
the tensile film.  This is the thin-film form of the classical
film-bending result associated with Stoney's analysis
\cite{stoney1909tension}.

\subsection{Silicon wafer restrained against bending but free to move in-plane}

In the second case, the wafer is constrained to have zero curvature but is
allowed to undergo a uniform in-plane displacement.  Thus,

\begin{equation}
\kappa=0.
\end{equation}

The film force is balanced by a uniform in-plane stress in the silicon:

\begin{equation}
M_sT_s\epsilon_s
=
-N_f.
\end{equation}

The strain throughout the silicon is consequently uniform, and the strain
at the top surface is

\begin{equation}
\boxed{
\epsilon_{s,\mathrm{top}}^{\mathrm{flat}}
=
-\frac{N_f}{M_sT_s}
=
-\frac{\sigma_fT_f}{M_sT_s}
}.
\label{eq:flat_strain}
\end{equation}

Comparing Eqs.~\ref{eq:free_bending_strain} and
\ref{eq:flat_strain}, the top-surface strain is four times larger when the
wafer is free to bend:

\begin{equation}
\left|
\frac{\epsilon_{s,\mathrm{top}}^{\mathrm{bend}}}
{\epsilon_{s,\mathrm{top}}^{\mathrm{flat}}}
\right|
=4.
\end{equation}

\subsection{Silicon wafer restrained against bending and in-plane motion}

Finally, suppose that the wafer is attached to a sufficiently rigid support
at its corners so that it can neither bend nor undergo a net in-plane
displacement.  In the idealized limit, the in-plane displacement constraint
imposes

\begin{equation}
\epsilon_{s,\mathrm{top}}^{\mathrm{clamped}}=0.
\label{eq:clamped_strain}
\end{equation}

The film force is then balanced by reaction forces at the supports rather
than by elastic deformation of the silicon wafer.  Equation
\ref{eq:clamped_strain} is therefore a boundary-condition result and is
not obtained by setting \(N_f=0\) in the force-balance equations.

This case assumes that the corner attachments are sufficiently rigid to
suppress the relevant in-plane displacement throughout the wafer.  If only
small portions of the corners are glued, the strain between the attachment
points will generally be nonuniform and a two-dimensional elasticity or
finite-element calculation would be required.

\subsection{Numerical evaluation}

The parameters are

\begin{equation}
T_f=200\,\mathrm{nm},
\qquad
T_s=525\,\mu\mathrm{m},
\qquad
\sigma_{\mathrm{dep}}=2.00\,\mathrm{GPa},
\qquad
\sigma_{\mathrm{th}}\simeq0.25\,\mathrm{GPa}.
\end{equation}

For a (100) silicon wafer, using
\(C_{11}=165.7\,\mathrm{GPa}\) and
\(C_{12}=63.9\,\mathrm{GPa}\) gives

\begin{equation}
M_s
=
C_{11}+C_{12}
-
\frac{2C_{12}^{\,2}}{C_{11}}
=
180.3\,\mathrm{GPa}.
\end{equation}

The total tensile film stress is therefore

\begin{equation}
\sigma_f
=
\sigma_{\mathrm{dep}}+\sigma_{\mathrm{th}}
=
2.00\,\mathrm{GPa}+0.25\,\mathrm{GPa}
=
2.25\,\mathrm{GPa}.
\end{equation}

The corresponding film force per unit width is

\begin{equation}
N_f
=
\sigma_fT_f
=
(2.25\times10^9\,\mathrm{Pa})
(200\times10^{-9}\,\mathrm{m})
=
450\,\mathrm{N\,m^{-1}}.
\end{equation}

The characteristic flat-wafer strain scale is

\begin{equation}
\frac{N_f}{M_sT_s}
=
\frac{
(450\,\mathrm{N\,m^{-1}})
}{
(180.3\times10^9\,\mathrm{Pa})
(525\times10^{-6}\,\mathrm{m})
}
=
4.75\times10^{-6}.
\end{equation}

Thus, the film-induced strain at the top of the silicon is

\begin{align}
\epsilon_{s,\mathrm{top}}^{\mathrm{bend}}
&=
-4\frac{N_f}{M_sT_s}
=
-1.90\times10^{-5},
\\[4pt]
\epsilon_{s,\mathrm{top}}^{\mathrm{flat}}
&=
-\frac{N_f}{M_sT_s}
=
-4.75\times10^{-6},
\\[4pt]
\epsilon_{s,\mathrm{top}}^{\mathrm{clamped}}
&=0.
\end{align}

Equivalently,

\begin{center}
\begin{tabular}{lcc}
\hline
Boundary condition & Top-surface strain in silicon & Strain in microstrain \\
\hline
Free to bend
& \(-1.90\times10^{-5}\)
& \(-19.0\,\mu\varepsilon\) \\

Flat, free to translate in-plane
& \(-4.75\times10^{-6}\)
& \(-4.75\,\mu\varepsilon\) \\

Flat and fixed in-plane
& \(0\)
& \(0\,\mu\varepsilon\) \\
\hline
\end{tabular}
\end{center}

The negative values in the first two cases indicate compression in the
silicon at the film interface.  The factor of four between the free-bending
and flat cases is a consequence of the superposition of the uniform
membrane strain and the bending strain at the top surface.

The values above are the additional elastic strains generated by the film
stress.  If the strain is instead defined relative to a stress-free silicon
crystal at room temperature, the silicon's own thermal contraction must also
be included.  Earlier measurements by Gibbons found that the thermal
expansion coefficient of silicon becomes negative below approximately
\(120\,\mathrm{K}\) \cite{Gibbons1958}.  Ref.~\cite{Middelmann2015} finds an
approximate contraction of
$\epsilon_{\mathrm{Si}}^{\mathrm{thermal}}
\simeq
-2.15\times 10^{-4}$
between room temperature and \(0\,\mathrm{K}\), using an extrapolation of
their low-temperature length fit. 
With this
alternative reference, the total in-plane strains at the top of the silicon
would be approximately

\begin{align}
\epsilon_{s,\mathrm{top}}^{\mathrm{total,bend}}
&\simeq
-2.15\times10^{-4}
-1.90\times10^{-5}
=
-2.34\times10^{-4},
\\[4pt]
\epsilon_{s,\mathrm{top}}^{\mathrm{total,flat}}
&\simeq
-2.15\times10^{-4}
-4.75\times10^{-6}
=
-2.20\times10^{-4}.
\end{align}

For the perfectly in-plane-clamped case, the geometric strain relative to
the room-temperature support is zero by construction.  Relative to the
freely contracting silicon lattice at \(0\,\mathrm{K}\), the clamped silicon
has a tensile elastic strain of approximately
\(2.15\times10^{-4}\), which is supplied by the support reaction.

\section{Details of calculation of strain-induced ordering of strain dipoles}
\label{supp_sec:ordering_of_strain_dipoles}
This section discusses the ordering of strain dipoles associated with TLS induced by large in-plane compressive stress.
It also provides details of the calculations used to generate Fig.~3 in the main text.
ChatGPT 6.1 Sol Extra High was used to aid the calculations and the construction of Fig.~3 in the main text and Fig.~\ref{fig:strain_dipole} in the Supplemental material.

We first discuss the coupling between TLS and external strain.
This coupling is discussed in detail in Refs.~\cite{PhysRevLett.124.075902,PhysRevB.104.134203}, so the arguments here are qualitative, aiming to (1) justify intuitively the analogy between strain and electric dipoles even though a strain dipole is a tensor and an electric field dipole is a vector, and (2) discuss the importance of disorder when one considers the coupling between a uniform strain and a TLS dipole.

We first discuss the differences and similarities of strain dipoles and electric dipoles.
Electric dipoles are vectors, but strain dipoles are tensors~\cite{leibfried1978point} that can be represented using the magnitudes of the principal components of an ellipsoid (or an ellipse in two dimensions).

In the physical system the external stress is essentially uniform, consisting of an in-plane compression and an out-of-plane expansion (strain gradients are small because the strain varies as a function of height on the length scale of the wafer thickness of $\sim$0.5~mm, which is many orders of magnitude larger than the size of the TLS).
Because of this uniformity, the coupling between the TLS strain dipole and the applied strain is largest for TLSs that have some asymmetry.
The metal-silicon interface has significant disorder, so it is reasonable to expect a typical TLS to be asymmetric.

Fig.~\ref{fig:strain_dipole} illustrates a simple asymmetric situation, showing the distortion of a configuration of 5 ``cage'' particles connected to nearest neighbors by Hooke's Law springs, with the interstitial particle interacting with nearest host neighbors via Hooke's law springs with smaller spring constants.
The strain dipole $S$ of a TLS is defined as half the difference of the strain tensors of the two different configurations A and B (A-B is  indicated in the right panel of Fig.~\ref{fig:strain_dipole}~\footnote{For Hooke's law springs there is an ambiguity in the solution because a square cage has a shear degeneracy; we have chosen the configuration with reflection symmetry, which could be imposed in a physically reasonable manner by using non-Hookean springs.}. 
If we define the strain dipole to be $S=\frac{1}{2}(A-B)$
and the reference configuration $R$ as $R=\frac{1}{2}(A+B)$, then $A=R+S$ and $B=R-S$, so the state of the TLS can be encoded in an Ising variable.
In Fig.~3 in the main text the two different TLS configurations A and B are indicated by strain ellipsoids with the two different colors purple and red. 
\begin{figure}[!tbp]
    \centering
     \includegraphics[width=0.96\linewidth]{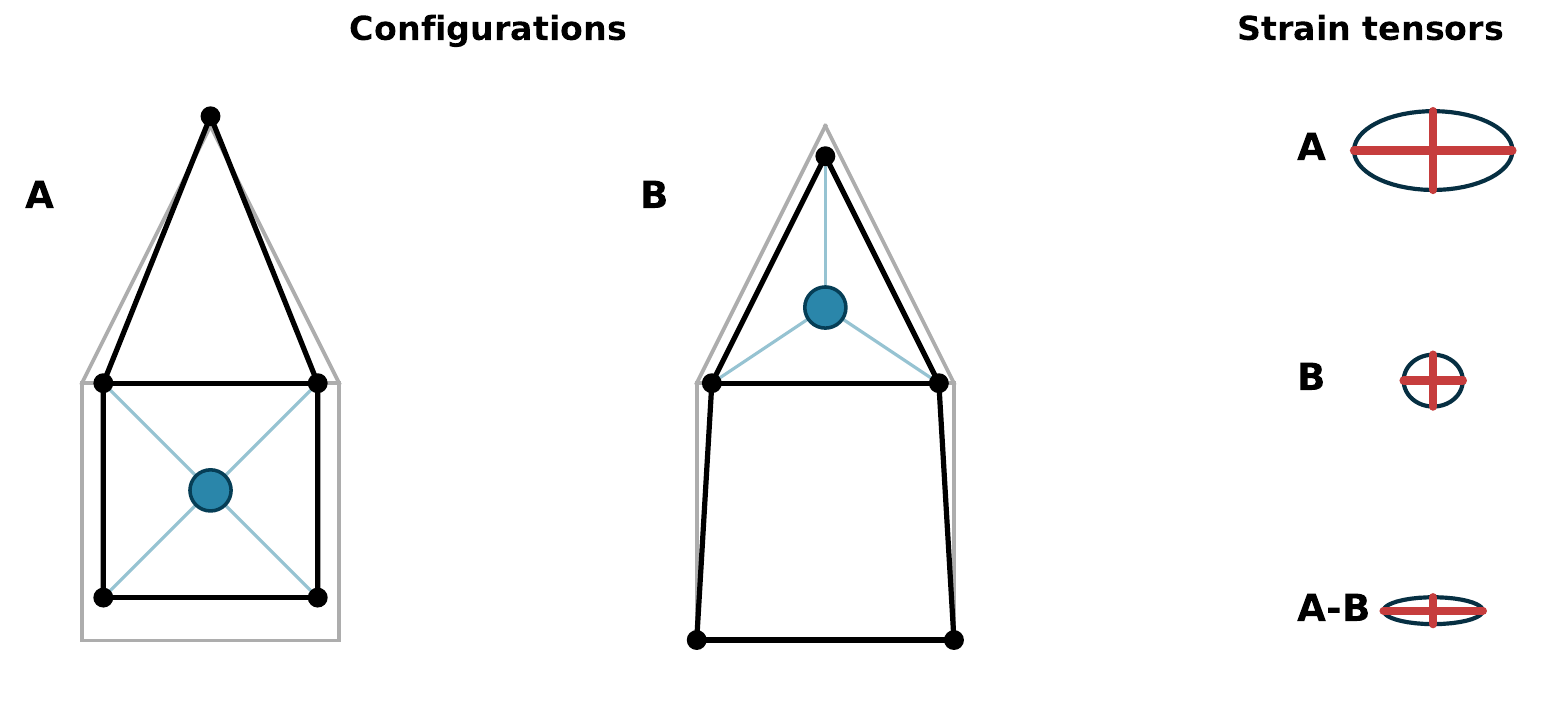}
 \caption{Illustration of the definition of a strain dipole associated with a TLS. 
 This figure shows a cartoon in which
    the TLS
 consists of a ``cage'' of five particles connected by Hooke's law springs with spring constant $K_{\rm cage}=1$ and the undistorted lengths indicated, together with an interstitial particle that can be in one of the two positions.
 The length unit is chosen so the length of the side of the undistorted square is 1.
    In both configurations A and B the interstitial particle is coupled to the nearest neighbor cage particles with Hooke's law springs with natural length zero and spring constant $K_{\rm int}=0.40$, indicated by pale blue lines.  
    Gray lines show the undistorted configuration of the cage.
    The lowest energy configuration is shown using black lines for the cage and a blue disk for the interstitial.
    For display, the deformed cages are registered to the gray reference at the roof-base midpoint. The square in the cage has a shear degeneracy for pure Hooke's law springs, but the symmetric configuration shown here would be stabilized by introducing a nonlinearity into the cage spring forces, so the configuration is physically reasonable. 
    The configurations A and B in the left panel show the strains induced by an interstitial particle in two different positions.
    The right panel shows the principal axes of the Green–Lagrange strain tensors~\cite{BonetWood2008}, obtained from a best affine fit to the equilibrium configuration of the five cage particles in each configuration. The semiaxes of the ellipses and continuous principal-axis segments shown in red are proportional to the absolute principal strains on one common scale. 
    For this example, all strains are compressive.     
    The strain dipole of the TLS is defined to be $\frac{1}{2}(A-B)$.
In Fig.~\ref{fig:strain_dipole_ordering} in the main text, the dipoles are represented three-dimensionally by ellipsoids, with a color-coded Ising variable indicating the configuration of a given TLS.
} %end caption
    \label{fig:strain_dipole}
\end{figure}
%\clearpage

We now discuss the simulations employed to make Fig.~\ref{fig:strain_dipole_ordering} in the main text, which illustrates the ordering of a collection of strain dipoles induced by applied uniform strain.
ChatGPT was used to make Fig.~\ref{fig:strain_dipole_ordering}, and discussion below is a human-edited version of ChatGPT's description of the methods.

Fig.~\ref{fig:strain_dipole_ordering} shows configurations of a system of $N=36$ fixed two-site interstitial defects in a thin-film
geometry. 
The occupation variable $\sigma_i=\pm1$ labels the two allowed
atomic positions of defect $i$. The elastic-dipole tensor of defect $i$ is written as
\begin{equation}
 P^{(i)}(\sigma_i)=\overline P^{(i)}+
                 \frac{\sigma_i}{2}\Delta P^{(i)}.
\end{equation}
For each defect, \(\Delta P^{(i)}\) is the fixed difference between
the elastic-dipole tensors of its two local configurations, which
need not share principal axes. 
The variable \(\sigma_i\) specifies
which configuration is occupied. 
The figure depicts the principal
axes of \(\Delta P^{(i)}\), 
with color indicating \(\sigma_i\).

\subsection{Energy and elastic Green tensor}

The dimensionless energy minimized in the calculation is
\begin{equation}
 H =
 \frac{1}{2}
 \sum_{i=1}^{N}
 \sum_{\substack{j=1\\j\ne i}}^{N}
 J_{ij}\sigma_i\sigma_j
 -
 \sum_{i=1}^{N}(h_i+b_i)\sigma_i.
 \label{eq:sd-energy}
\end{equation}

The pair coefficients are
\begin{equation}
 J_{ij} =
 30
 \sum_{a=1}^{3}
 \sum_{b=1}^{3}
 \sum_{c=1}^{3}
 \sum_{d=1}^{3}
 \Delta P^{(i)}_{ab}\,
 G_{ac,bd}(\mathbf r_i-\mathbf r_j)\,
 \Delta P^{(j)}_{cd},
 \qquad J_{ii}=0.
 \label{eq:sd-pair}
\end{equation}

The applied-strain biases are
\begin{equation}
 b_i =
 80
 \sum_{a=1}^{3}
 \sum_{b=1}^{3}
 \Delta P^{(i)}_{ab}\,e_{ab},
 \qquad
 e=\mathrm{diag}(-1,-1,0.12).
 \label{eq:sd-bias}
\end{equation}

Here the Cartesian indices \(1,2,3\) correspond to \(x,y,z\), and
\[
 G_{ac,bd}(\mathbf r)
 =
 \frac{\partial^2 G_{ac}(\mathbf r)}
      {\partial r_b\,\partial r_d}.
\]
For the zero-applied-strain
calculation $b_i=0$; the strained calculation uses Eq.~(\ref{eq:sd-bias}).

The host is represented by the Kelvin Green tensor of an unbounded isotropic
elastic medium, with $\nu=0.30$ and $\mu=1$ in model units
\cite{Clouet2018}:
\begin{equation}
 G_{ac}(\mathbf r)=\frac{(3-4\nu)\delta_{ac}+n_an_c}
                        {16\pi\mu(1-\nu)r},\qquad
 n_a=\frac{r_a}{r}.
\end{equation}
Its second derivative is evaluated analytically as
\begin{equation}
 G_{ac,bd}(\mathbf r)=\frac{\mathcal A_{acbd}(\mathbf n)}
                            {16\pi\mu(1-\nu)r^3},
\end{equation}
where
\begin{eqnarray}
 \mathcal A_{acbd}&=&(3-4\nu)\delta_{ac}(3n_bn_d-\delta_{bd})
                  +\delta_{ad}\delta_{cb}+\delta_{cd}\delta_{ab}
                  \nonumber\\
 &&-3\bigl(\delta_{ad}n_cn_b+\delta_{cd}n_an_b
       +\delta_{ab}n_cn_d+\delta_{cb}n_an_d+\delta_{bd}n_an_c\bigr)
                  \nonumber\\
 &&+15n_an_cn_bn_d.
\end{eqnarray}
All pairs are included without a cutoff, periodic images, or self interactions.

The coefficients $30$ and $80$ specify the chosen model normalization. They
are not dimensional material constants. When the physical elastic dipoles
are parameterized as $\overline P+\sigma\Delta P/2$, the physical pair
coefficient contains a factor $1/4$, while the coupling to an imposed physical
strain is 
$
 E_{\mathrm{strain},i}
 =
 -\frac{\sigma_i}{2}
 \sum_{a=1}^{3}
 \sum_{b=1}^{3}
 \Delta P^{(i)}_{ab}\,\epsilon_{ab}.
$. 
These factors must be included when
mapping the numerical coefficients to dimensional quantities. In particular,
$e$ specifies relative strain components; its entry $-1$ does not represent
a literal physical compression of unit magnitude. Contributions linear in
$\sigma_i$ from fixed mean tensors can be incorporated in the local biases.

The ratio $80/5=16$ compares the applied-bias coefficient with the standard
deviation of the quenched biases. The actual applied bias at each site also
contains 
\(\sum_{a=1}^{3}\sum_{b=1}^{3}
  \Delta P^{(i)}_{ab}e_{ab}\)
and therefore need not be sixteen times that
standard deviation.

\subsection{Positions, tensors, and random distributions}

The lateral positions, measured in grid-spacing units, are
$x_i=m_i+1/2+\eta_{xi}$ and $y_i=n_i+1/2+\eta_{yi}$, where
$m_i,n_i\in\{0,\ldots,5\}$ enumerate a $6\times6$ grid and each
$\eta$ is independent and uniform on $[-0.19,0.19)$. Fractional depths are
\begin{equation}
 f_{zi}=\mathrm{clip}(0.50+\zeta_i,\,0.28,\,0.72),\qquad
 \zeta_i\sim\mathcal N(0,0.105^2).
\end{equation}
The interaction coordinates are $\mathbf r_i=(x_i,y_i,0.50f_{zi})$ and
the fractional drawing coordinates are $(x_i/6,y_i/6,f_{zi})$.
Here $\mathcal N(m,s^2)$ denotes a normal distribution with mean $m$
and standard deviation $s$. Clipping sets samples outside the stated bounds
to the nearest endpoint rather than redrawing them.

The fixed difference tensors have the form
\begin{equation}
 \Delta P^{(i)}=-0.40I+1.40\,\mathbf u_i\mathbf u_i^{\mathsf T},
\end{equation}
so their principal values are $(-0.40,-0.40,1.00)$. Exactly nine sites are
chosen uniformly without replacement to comprise a nearly-in-plane minority.
For the other 27 sites, the polar angle is uniform between $10^\circ$ and
$45^\circ$ from the film normal. Minority polar angles are
$\mathrm{clip}(\pi/2+\xi_i,1.25,1.89)$ radians, with
$\xi_i\sim\mathcal N(0,0.12^2)$. All azimuths are independent and uniform
on $[0,2\pi)$. Thus the backbone distribution is uniform in polar angle,
not in solid angle. The local biases are independently sampled as
$h_i\sim\mathcal N(0,5^2)$.

All draws use NumPy's PCG64 generator initialized by
\texttt{default\_rng(20261009)}. One sequential stream generates positions,
orientations and subset membership, local fields, zero-field annealing, and
then strained annealing. Initial occupations are independent with equal
probabilities for $+1$ and $-1$. Trial sites are sampled uniformly from the
36 indices. Positive-energy Metropolis tests use uniform variates on $[0,1)$.

\subsection{Minimization and rendering}

For each bias condition, 32 random initial configurations are annealed over
75 logarithmically spaced temperatures from $2.5$ to $0.012$ in units with
$k_{\rm B}=1$. At each temperature $10N=360$ single-site flips are attempted.
A proposed flip is accepted if it lowers the energy or with probability
$\exp(-\Delta H/T)$ otherwise. The flip energy is
\begin{equation}
 \Delta H_i=-2\sigma_i\left[\sum_jJ_{ij}\sigma_j-(h_i+b_i)\right].
\end{equation}
Each run is followed by deterministic descent, repeatedly flipping the site
with the most negative $\Delta H_i$, until no value is below $-10^{-12}$.
The lowest energy attained over the 32 runs is retained. These are
single-flip-stable low-energy states, not certified global ground states.
The annealing schedule is an optimization procedure, not a model of measured
cooling rates or transition kinetics.

Positions, tensor axes, local biases, and pair coefficients are identical
in the two calculations; only $b_i$ changes. The drawing maps fractional
positions onto boxes of lengths $(3.60,2.84,0.30)$ and $(3.12,2.46,0.345)$.
The displayed deformation is visually enlarged and specified independently
of the energetic bias. It does not update the interaction coordinates or
the coupling matrix. 
Symbols representing the  defects oriented nearly in-plane are drawn at opacity $0.38$ and
symbols representing predominantly out-of-plane defects are drawn at opacity $0.95$.

The calculation is illustrative and does not include elastic anisotropy,
film-surface image interactions, or substrate boundary conditions. Numerical
checks compare the analytic Hessian against independent finite differences
and verify reciprocity of the pair coefficients and single-flip stability
of both saved states. The zero-field energy for the specified realization
is $H=-145.127673$, rounded to six decimals in model units.

\begin{table}[t]
\caption{\label{tab:sd-numerics}Numerical parameters of the elastic-dipole calculation.}
\centering\small
\begin{tabular}{ll}
\hline\hline
Quantity & Value \\
\hline
Site count and seed & $36$; \texttt{20261009} \\
Lateral jitter & $U(-0.19,0.19)$ grid spacings \\
Depth & \shortstack[l]{$f_z=\mathrm{clip}(0.50+\mathcal N(0,0.105^2),0.28,0.72)$\\$z=0.50f_z$ in grid-spacing units} \\
Backbone axes & $27$ sites; $\theta\sim U(10^\circ,45^\circ)$ \\
Minority axes & \shortstack[l]{$9$ sites; $\theta=\mathrm{clip}(\pi/2+\mathcal N(0,0.12^2),1.25,1.89)$\\Angles in radians for this row} \\
Azimuths & $\phi\sim U(0,2\pi)$ \\
Tensor eigenvalues & $(-0.40,-0.40,1.00)$ \\
Elastic constants & $\nu=0.30$, $\mu=1$ \\
Pair prefactor & $30$ \\
Quenched biases & $h_i\sim\mathcal N(0,5^2)$ \\
Strain template and bias prefactor & $e=\mathrm{diag}(-1,-1,0.12)$; $80$ \\
Restarts & $32$ per bias condition \\
Annealing & $75$ logarithmic temperatures: $2.5$ to $0.012$ \\
Attempts per temperature & $360$ \\
Descent tolerance & $10^{-12}$ in energy-change units \\
\hline\hline
\end{tabular}
\end{table}

\subsection{Discussion of Fig.~\ref{fig:strain_dipole_ordering}}

Fig.~\ref{fig:strain_dipole_ordering} uses 18 explicitly specified defect
positions, fixed axes, and occupations to illustrate the sequence from an
unstrained disordered substrate to a strained substrate with unchanged
occupations and then to an occupation pattern that is ordered because of the applied strain. 
Dashed outlines mark the unstrained reference
geometry. The labels ``Ordering transition'' and ``Thermal reset'' describe
the intended conceptual sequence and do not denote calculated transition
temperatures, rates, or trajectories.

%\clearpage
%\bibliography{main} 

\end{document}